\documentclass[aip,jap,reprint]{revtex4-2}
\usepackage{epsfig,graphicx,times}
\usepackage{bm}
\usepackage[T1]{fontenc}
\usepackage{mathptmx}
\usepackage{etoolbox}
\usepackage{ulem}
\usepackage{color}
\usepackage{amstext}
\usepackage{amsmath}
\usepackage{amssymb}            
\usepackage{graphicx}           
\usepackage{latexsym}
\usepackage{float}
\usepackage{hyperref}
\usepackage{cleveref}
\usepackage{subcaption} 
\usepackage{overpic}     
\usepackage{tikz}

\begin{document}

\title{Alternating-Bias Assisted Annealing of Micron-scale Josephson Junctions}
\author{Qingyu Wang}
	\affiliation{National Laboratory of Solid State Microstructures, Nanjing University, Nanjing 210093, China}
	\affiliation{Shishan Laboratory, Nanjing University, Suzhou 215163, China}
	\affiliation{Jiangsu Key Laboratory of Quantum Information Science and Technology, Nanjing University, Suzhou 215163, China}

\author{Jie Zhao}
	\email[]{jiezhao@nju.edu.cn}
	\affiliation{National Laboratory of Solid State Microstructures, Nanjing University, Nanjing 210093, China}
	\affiliation{Shishan Laboratory, Nanjing University, Suzhou 215163, China}
	\affiliation{Jiangsu Key Laboratory of Quantum Information Science and Technology, Nanjing University, Suzhou 215163, China}

\author{Wenchang Yan}
	\affiliation{National Laboratory of Solid State Microstructures, Nanjing University, Nanjing 210093, China}
	\affiliation{Shishan Laboratory, Nanjing University, Suzhou 215163, China}
	\affiliation{Jiangsu Key Laboratory of Quantum Information Science and Technology, Nanjing University, Suzhou 215163, China}

\author{Wei Xin}
	\affiliation{National Laboratory of Solid State Microstructures, Nanjing University, Nanjing 210093, China}
	\affiliation{Shishan Laboratory, Nanjing University, Suzhou 215163, China}
	\affiliation{Jiangsu Key Laboratory of Quantum Information Science and Technology, Nanjing University, Suzhou 215163, China}  

\author{Yang Yu}
\affiliation{National Laboratory of Solid State Microstructures, Nanjing University, Nanjing 210093, China}
\affiliation{Shishan Laboratory, Nanjing University, Suzhou 215163, China}
\affiliation{Jiangsu Key Laboratory of Quantum Information Science and Technology, Nanjing University, Suzhou 215163, China}
\affiliation{Synergetic Innovation Center of Quantum Information and Quantum Physics, University of Science and Technology of China, Hefei, Anhui 230026, China}
\affiliation{Hefei National Laboratory, Hefei 230088, China}

\date{\today}

\begin{abstract}

Alternating-bias assisted annealing (ABAA) has been effectively utilized to tune the normal-state resistance of sub-micron Josephson junctions (JJs). However, how the annealing efficiency is affected by pre-annealing thermal history, oxidation exposure, and junction geometry remains unexplored for micron-scale devices. Here, we systematically investigate the ABAA behavior in micron-scale JJs to address the growing demands of modern superconducting devices. The dependence of resistance tuning on the pre-annealing heating time, annealing temperature, bias voltage, oxidation exposure, junction linewidth, and aspect ratio is thoroughly characterized. Our results will contribute a predictive framework for the precise resistance control of micron-scale JJs, thereby guiding the deterministic fabrication of high-performance superconducting quantum hardware.
\end{abstract}

\maketitle

Superconducting quantum circuits have become a cornerstone of quantum information processing and quantum metrology~\cite{Krantz2019,Blais2021,Arute2019QuantumSupremacy, Macklin2015JTWPA}. At the heart of these circuits lie Josephson junctions (JJs), which serve as the indispensable nonlinear elements~\cite{Josephson1962,Ambegaokar1963,Koch2007,Blais2004a}. Among various architectural designs, the transmon remains the most prevalent superconducting qubit. To date, the physical properties of sub-micron JJs, which serve as the building blocks of standard transmons, have been extensively characterized regarding their aging and annealing properties~\cite{Pavolotsky2011NbAlAnnealing,Koppinen2007TunnelStabilization,pop2012fabrication,abaaprecision,budoyo2026characterization} as well as their fabrication uniformity~\cite{kempf2013characterization,osman2021simplified,Kreikebaum2020WaferScaleJJ,pishchimova2023improving,takahashi2023uniformity,moskaleva2025wafer}. Nonetheless, interest has recently expanded toward devices with larger junction areas. Driven by the need to minimize device footprints and streamline fabrication, a multitude of superconducting quantum devices utilizing micron-scale JJs have recently been explored. Notable examples include merged-element transmons (Mergemons)~\cite{MergedElementTransmon2020,Mamin2021,SiliconMET2022}, merged-element Josephson parametric amplifiers (MEJPAs)~\cite{sun2025broadband}, and traveling-wave parametric amplifiers (TWPAs)~\cite{Macklin2015JTWPA,Planat2020PhotonicCrystalJTWPA,Chang2025JTWPA,Boselli2025JTWPAEchoMitigation}. Despite their growing importance, however, a systematic and comprehensive investigation into the physical properties and fabrication physics of these micron-scale JJs is still conspicuously lacking.

According to the Ambegaokar-Baratoff (A-B) theory, the critical current of a Josephson junction is inversely proportional to its normal-state resistance ($R_{\rm N}$), which is typically characterized by its room-temperature resistance~\cite{Ambegaokar1963}. Consequently, the performance of superconducting devices is heavily dictated by the $R_{\rm N}$ of the constituent JJs. Given that achieving high-precision $R_{\rm N}$ solely through as-fabricated control remains challenging, reliable post-fabrication tuning methods are essential. For sub-micron JJs, various post-fabrication tuning strategies have been well established, including laser trimming~\cite{laserscaleup, Granata2007LaserTrim, laserhighperf, laserfixedfreq}, electron-beam annealing~\cite{ebeamanneal}, thermal annealing~\cite{red1fnoise, aljthermal, Pavolotsky2011NbAlAnnealing, Lehnert1992NbThermalAnneal, Koppinen2007TunnelStabilization,song2026improving} and alternating-bias assisted annealing (ABAA)~\cite{abaaoxide, abaaprecision, Kennedy2025}. Among these, ABAA has emerged as a powerful technique, distinguished by its localized operation and broad dynamic range. The efficiency of ABAA is governed by the Mott potential~\cite{Cabrera1949, abaaoxide, Kennedy2025}, which is fundamentally determined by the junction barrier growth process. Compared to sub-micron JJs, the fabrication of micron-scale JJs typically requires a wider span of oxidation exposure, while their larger area introduces spatial inhomogeneities in the structural properties of the ${\rm AlO}_{\rm x}$ tunnel barrier. These distinctions result in a dissimilar Mott potential in micron-scale JJs compared to their sub-micron counterparts. While ABAA is well-established for sub-micron devices, its underlying kinetics in micron-scale JJs remain largely unexplored.

\begin{figure*}[htb]
	\centering
	\includegraphics[width=\linewidth]{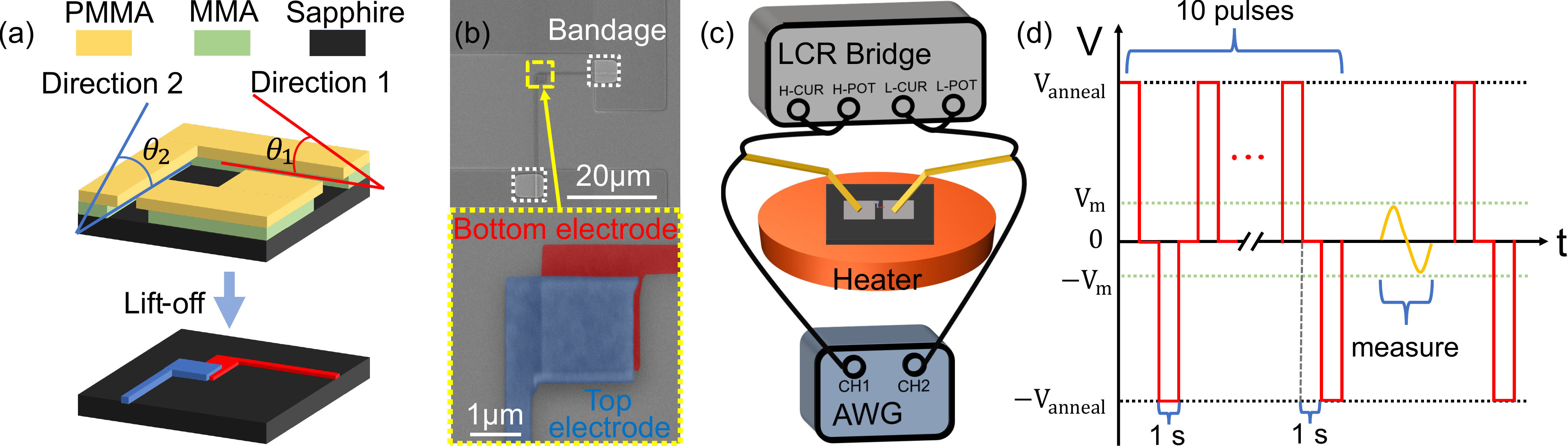}

	\caption{(a) Schematic diagrams of the PMMA/MMA pattern formed by double-layer e-beam lithography process. Red and blue blocks denote the bottom and top Al electrode of the micron-scale JJ, respectively. (b) Scanning electron microscope (SEM) image for a micron-scale JJ. (c) Simplified circuit diagram of the home-made manual probe station setup. (d) Schematic of the annealing and resistance measurement pulse sequence. Bias pulses of $V_{\rm anneal}$ are applied in groups of 10 consecutive pulses, each lasting $1\ {\rm second}$ with a $1\ {\rm second}$ inter-pulse interval. A low-amplitude pulse $V_{\rm m}$ is applied between groups to measure the junction resistance $R$.}
	\label{fig:picture1}
\end{figure*}

In this work, we systematically investigate the effects of alternating-bias-assisted annealing (ABAA) on micron-scale Josephson junctions (JJs). To circumvent the linewidth limitations inherent in the traditional Manhattan technique~\cite{Kreikebaum2020WaferScaleJJ}, these JJs are fabricated using a modified bridgeless Manhattan configuration~\cite{Mamin2021, Kreikebaum2020WaferScaleJJ, Costache2012MultiangleShadowEvap, Zhang2017BridgeFreeJJ}. Adopting the ABAA protocol previously established for sub-micron devices~\cite{abaaoxide,abaaprecision}, we first examine the dependence of annealing efficiency on the annealing temperature for these micron-scale JJs. Consistent with previous observations in sub-micron JJs~\cite{abaaoxide,abaaprecision}, the normal-state resistance change rate $\Delta R_{\rm N}/R_{\rm N}$ in micron-scale junctions exhibits a positive correlation with the annealing temperature. Extending beyond the baseline ABAA characterization, we systematically evaluate the annealing results with respect to pre-annealing thermal history, oxidation exposure, and junction geometry. Specifically, during the pre-annealing heating procedure, the normal-state resistance $R_{\rm N}$ remains constant. However, the subsequent normal-state resistance change rate $\Delta R_{\rm N}/R_{\rm N}$ induced by the ABAA process decreases monotonically with pre-annealing heating time, eventually approaching a saturation value. By applying ABAA to JJs fabricated with varying oxidation exposure, we further elucidate the relationship between junction breakdown probability and oxidation exposure, observing that this breakdown probability decreases with increasing oxidation exposure at a fixed annealing voltage. Distinct from sub-micron JJs~\cite{abaaoxide}, we also find that the annealing efficiency of micron-scale JJs is negatively correlated with the junction area. More surprisingly, the normal-state resistance change rate is highly sensitive to the aspect ratio (length-to-width ratio) of Josephson junctions. This systematic study of ABAA on micron-scale JJs paves the way for the precise scaling and deterministic fabrication of next-generation superconducting devices utilizing large-area Josephson junctions.

The micron-scale Josephson junctions are fabricated on 2-inch c-plane sapphire substrates. Initially, a $100\ {\rm nm}$ aluminum (Al) film is deposited on the substrate via an ultrahigh vacuum (UHV) electron-beam evaporation system. The base electrodes are defined by exposing a MICROPOSIT S1813 positive photoresist using a Heidelberg DWL66+ laser lithography system, followed by development in a tetramethylammonium hydroxide (TMAH)-based developer at room temperature and a subsequent TMAH wet-etching process to outline the external contact pads. To achieve the target junction geometry, we employ an optimized bridgeless Manhattan-style double-angle evaporation technique~\cite{Mamin2021,Kreikebaum2020WaferScaleJJ,Costache2012MultiangleShadowEvap,Zhang2017BridgeFreeJJ}. The micron-scale JJs are patterned using electron-beam lithography (EBL) with a PMMA A7/MMA EL11 bilayer resist. The wafer is developed in a 1:3 MIBK/IPA solution for $50\ {\rm s}$ and subsequently reloaded into the UHV e-beam evaporation system. As illustrated in Fig.~\ref{fig:picture1}(a), the bottom and top Al electrodes are evaporated at tilt angles of $\theta_{1}=\theta_{2}=35\ ^{\circ}$, with thicknesses of $40\ {\rm nm}$ and $80\ {\rm nm}$, respectively. The ${\rm AlO}_{\rm x}$ tunnel barrier sandwiched between these two layers is grown via in-situ oxidation of the bottom Al layer under oxygen pressures ranging from $50$ to $200\ {\rm Torr}$ for $4$ to $8\ {\rm h}$. After a lift-off process in N-Methylpyrrolidone (NMP) at $85^{\circ}{\rm C}$ for $2\ {\rm h}$, the core JJ structures are completed. To connect the junction electrodes to the external electrodes, an electrical bandage layer is patterned via laser lithography using the S1813 photoresist (soft-baked at $115^{\circ}{\rm C}$ for 1 min), followed by development in a Merck AZ developer for $25\ {\rm s}$. A $150\ {\rm nm}$ thick Al bandage layer is then deposited using the same evaporation system to ensure robust galvanic contact~\cite{Dunsworth2017CapacitiveLoss}, followed by a final lift-off step in NMP at $85^{\circ}{\rm C}$. A representative scanning electron microscopy (SEM) image of a fabricated JJ is presented in Fig.~\ref{fig:picture1}(b).

Prior to the ABAA process, we first measure the normal-state resistance $R_{\rm N}$ of each JJ. The ABAA process is implemented on a home-made probe station, which is schematically illustrated in Fig.~\ref{fig:picture1}(c). Alternating bias pulses are generated via an arbitrary waveform generator (Rigol DG4062), and the junction resistance $R$ after annealing is monitored in situ using a digital LCR bridge (Hameg HM8118). Throughout this process, the JJs are heated using a commercial PID-controlled hotplate  with a temperature stability of $\pm 1^{\circ}{\rm C}$. In each measurement cycle, 10 consecutive alternating bias pulses with an amplitude of $\pm V_{\rm anneal}$ are applied to form one pulse group. Both the pulse width and pulse interval are set to $1\ {\rm s}$ to ensure the annealing process operates stably within the creep regime while achieving a sufficiently high resistance tuning rate~\cite{Kennedy2025}. After each pulse group, the junction resistance is measured once using a low-amplitude measurement pulse $V_{\rm m}$ (approximately $0.1\ {\rm V}$ for $0.7\ {\rm s}$). The measured resistance $R$ is then used to calculate the normal-state resistance change rate via the equation $\Delta R_{\rm N}/R_{\rm N}=(R-R_{\rm N})/R_{\rm N}$. This sequence is repeated for a total of 20 times, as illustrated in Fig.~\ref{fig:picture1}(d).

\begin{figure}[htb]
	\centering
	\includegraphics[width=\linewidth]{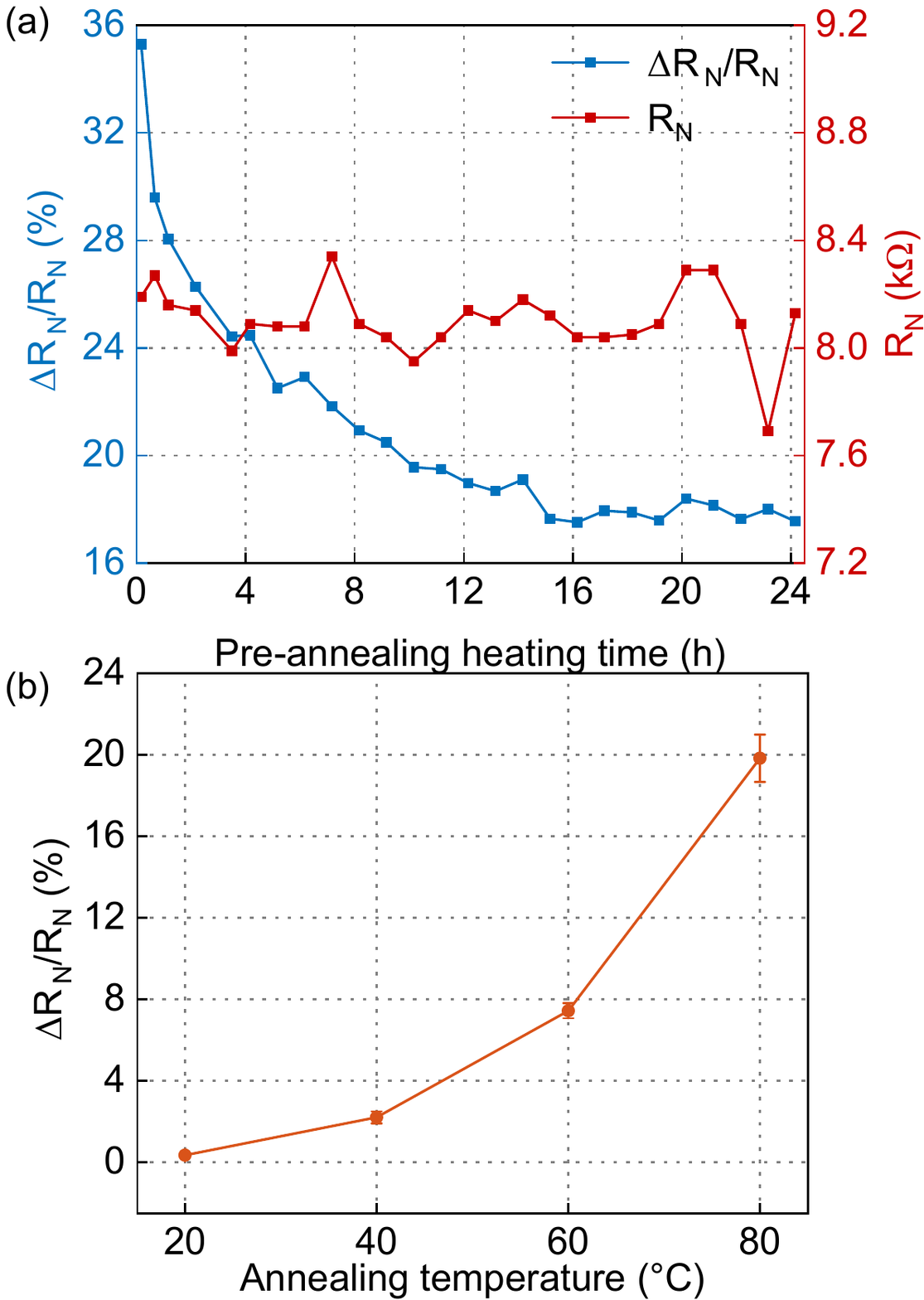}
	\caption{
	(a) Dependence of normal-state resistance change rate ($\Delta R_{\rm N}/R_{\rm N}$) and normal-state resistance ($R_{\rm N}$) with pre-annealing heating time at $80^{\circ}{\rm C}$. For a given pre-annealing heating duration, the red ($R_{\rm N}$) and blue ($\Delta R_{\rm N}/R_{\rm N}$) data points correspond to the same individual junction, whereas different time points represent distinct junctions.
	(b) Evolution of $\Delta R_{\rm N}/R_{\rm N}$ as a function of annealing temperature, following a 24-hour pre-annealing thermal treatment.}
	\label{fig:picture2}
\end{figure}

\begin{figure}[htb]
	\centering
	\includegraphics[width=\linewidth]{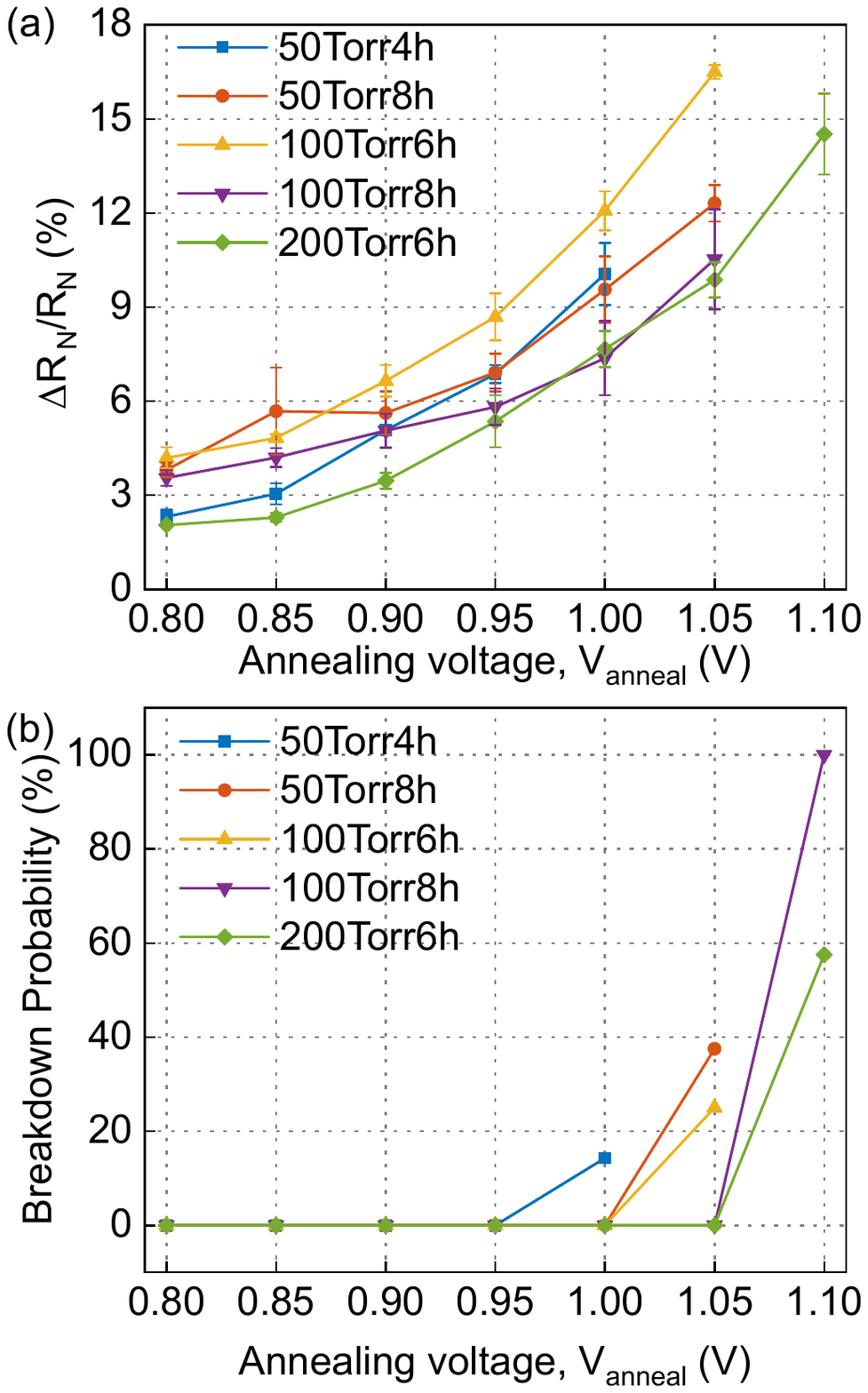}
	\caption{(a) Resistance change rate ($\Delta R_{\rm N}/R_{\rm N}$) as a function of annealing voltage ($V_{\rm anneal}$) across various oxidation exposures.
	(b) Breakdown probabilities as a function of annealing voltage ($V_{\rm anneal}$) across various oxidation exposures.}
	\label{fig:picture3}
\end{figure}

During the Josephson junction fabrication process, JJs unavoidably experience multiple heating treatments, particularly the extended lift-off process in NMP at $85^{\circ}{\rm C}$. These pre-annealing heating treatments can alter the barrier potential profile and consequently affect the subsequent ABAA outcomes. To quantify the impact of pre-annealing thermal history on the ABAA efficiency, we systematically investigate the influence of pre-annealing heating time on the junction normal-state resistance change rate. The junctions, with a width and length of $1.5\ {\rm \mu m}$, are oxidized in $200\ {\rm Torr}$ pure oxygen for $6\ {\rm h}$ and undergo two separate lift-off steps in NMP at $85^{\circ}{\rm C}$ for $2\ {\rm h}$ each (the junction lift-off and the bandage layer lift-off). Subsequently, the JJs are placed on the hotplate at $80^{\circ}{\rm C}$ for varying durations before the application of 200 ABAA pulses with an amplitude of $V_{\rm anneal} = 1.1\ {\rm V}$. The pre-annealing heating and all subsequent ABAA processes are carried out in ambient laboratory air. Remarkably, while the initial normal-state resistance before ABAA remains almost constant, the resulting resistance change rate $\Delta R_{\rm N}/R_{\rm N}$ exhibits a rapid early decline before stabilizing after approximately $16\ {\rm hours}$ of pre-annealing thermal treatment, as presented in Fig.~\ref{fig:picture2}(a). This trend indicates a structural relaxation process within the amorphous tunnel barrier. Specifically, the high-temperature pre-annealing heating provides the necessary activation energy for metastable ions or defects within the ${\rm AlO}_{\rm x}$ matrix to redistribute or annihilate. As the barrier undergoes structural relaxation toward a more ordered and thermodynamically stable configuration, the density of active sites susceptible to the alternating bias decreases, thereby reducing and eventually saturating the resistance change rate.

To eliminate the influence of pre-annealing thermal history, we standardize the $85^{\circ}{\rm C}$ NMP lift-off process following the bandage layer deposition to a duration of $24\ {\rm h}$ for all subsequent experiments. This protocol ensures that the observed variations in resistance change rates during the ABAA process are primarily governed by the specific parameters under investigation, thereby mitigating discrepancies arising from divergent thermal histories. With the thermal history effectively controlled, we evaluate how the annealing temperature, varying from $20^{\circ}{\rm C}$ to $80^{\circ}{\rm C}$, affects the resistance change rate, as illustrated in Fig.~\ref{fig:picture2}(b). The JJs, featuring nominal lateral dimensions of $1.5\times1.5\ \mu{\rm m}^2$, are oxidized in $100\ \rm Torr$ pure oxygen for $6\ \rm h$. During the ABAA process, the JJs are annealed using pulses with an amplitude of $V_{\rm anneal} = 1.05\ {\rm V}$. At room temperature ($20^{\circ}{\rm C}$), the induced resistance change is negligible owing to the high ion migration barrier within the amorphous oxide layer. As the temperature rises, the rate of resistance change increases sharply. This temperature dependence indicates that thermal activation facilitates ion migration under the influence of the periodic electric field. This confirms that ABAA in micron-scale JJs operates as a synergistic process: thermal energy reduces the effective potential barrier, while the bias voltage provides the directional driving force for defect reconfiguration.

\begin{figure*}[htb]
	\centering
	\includegraphics[width=\linewidth]{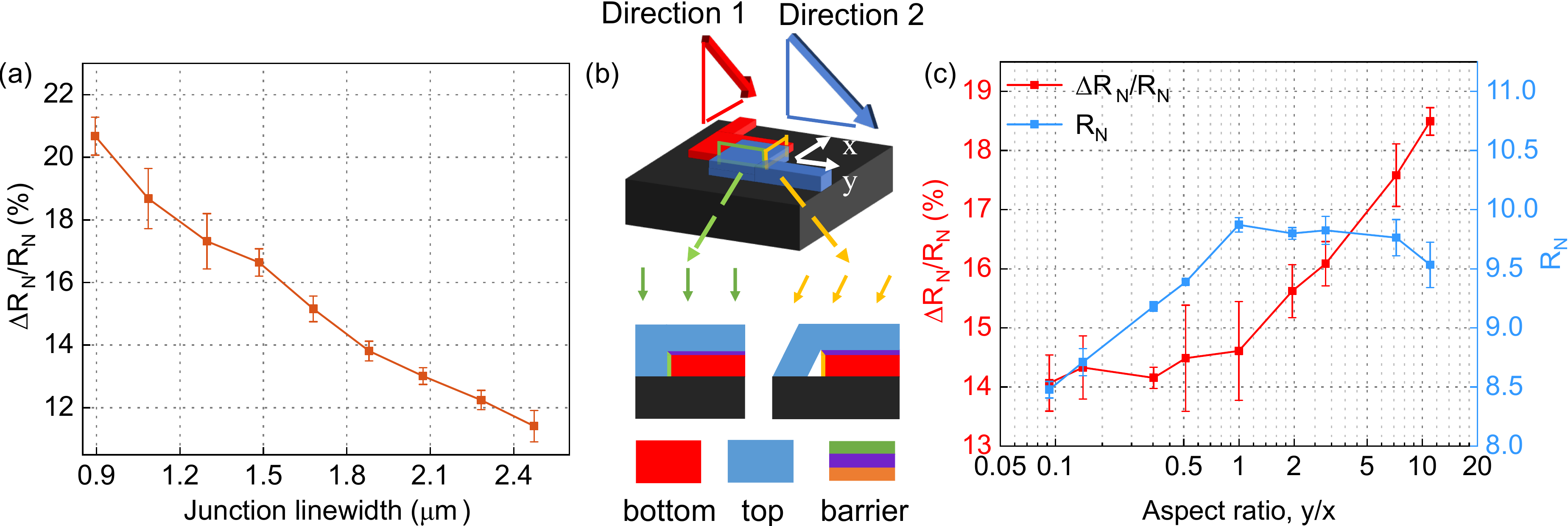}

\caption{(a) Resistance change rate ($\Delta R_{\rm N}/R_{\rm N}$) versus junction linewidth. (b) Schematic of the sidewall structure and its formation process. For the sidewall parallel to direction 2, the deposition flux facilitates structural continuity and a high-quality interface that enables efficient oxygen ion migration; conversely, shadow effects induce a disordered interface on the perpendicular sidewall, detrimentally suppressing the tuning response. (c) Evolution of $\Delta R_{\rm N}/R_{\rm N}$ and $R_{\rm N}$ as a function of the junction aspect ratio ($y/x$) under a constant junction area ($xy \approx 2.3\ {\rm \mu m^2}$).}
\label{fig:picture4}
\end{figure*}

Mechanistically, the applied annealing voltage $V_{\rm anneal}$ establishes an intense electric field ($E = V_{\rm anneal}/d$) across the tunnel barrier, providing a directional driving force that tilts the local potential landscape for ion hopping. To evaluate this effect, we examine the dependence of the normal-state resistance change rate on the annealing bias. As illustrated in Fig.~\ref{fig:picture3}(a), the tuning efficiency is highly sensitive to $V_{\rm anneal}$. Here, we quantify the oxidation exposure by the product of the oxygen pressure (in Torr) and the oxidation time (in hours)~\cite{384565,chen_distinguishing_2024,6967749,7851016}. Across all tested levels of oxidation exposure ($50$-$200\ {\rm Torr}$, $4$-$8\ {\rm h}$), the normal-state resistance change rate $\Delta R_{\mathrm{N}}/R_{\mathrm{N}}$ increases monotonically with $V_{\rm anneal}$ in the range of $0.8$ to $1.1\ {\rm V}$, indicating a field-activated transport behavior. This tendency is well captured by a microscopic physical picture: the escalation of the bias voltage enhances the electric field, enabling a larger population of aluminum and oxygen ions or defects to overcome their local activation energy barriers and migrate between metastable sites. This accelerates the structural reconfiguration within the amorphous barrier, thereby increasing the observed normal-state resistance change rate $\Delta R_{\mathrm{N}}/R_{\mathrm{N}}$.

Meanwhile, we examine the dependence of the breakdown probabilities on the annealing voltages at different oxidation exposures. Fig.~\ref{fig:picture3}(b) reveals that the junction breakdown probability is highly dependent on the oxidation exposure of the JJs. Specifically, JJs subjected to more intense oxidation are capable of sustaining elevated annealing voltages. This trend is consistent with the Cabrera-Mott theory, which dictates that the elevated oxidation exposure yields a thicker tunnel barrier $d$~\cite{Cabrera1949, Cai2012}. Because the tunnel barrier thickens under greater oxidation exposure, the average electric field ($E =V_{\rm anneal}/d$) is effectively mitigated for a given bias voltage. This reduction in the local electric field intensity substantially lowers the probability of dielectric breakdown, thereby expanding the permissible annealing voltage window for the ABAA process.

In merged-element superconducting quantum devices, the area of a Josephson junction is a pivotal geometric parameter, as it directly dictates the normal-state resistance $R_{\rm N}$ of the junction. Previous systematic ABAA studies on sub-micron JJs covered areas ranging from $0.05$ to $0.35 {\rm \mu m^{2}}$ with critical currents $20-30\ \text{nA}$, revealing only a weak negative area dependence of the resitance change $ 31\pm8\ \Omega /{\rm \mu m^{2}} $ across nearly an order of magnitude in area~\cite{abaaoxide,Kennedy2025}. In contarst, our investigations into micron-scale JJs reveal a distinctly different scaling behavior. To elucidate this size dependence, we characterize the resistance change rate for micron-scale JJs with varying linewidths and a fixed aspect ratio of unity (length equals width). For consistency, all JJs are oxidized under a pure oxygen pressure of $100\ \rm Torr$ for $6\ \rm h$, and constant ABAA pulses with an amplitude of $V_{\rm anneal}=1.05\ {\rm V}$ are applied in the annealing process. As illustrated in Fig.~\ref{fig:picture4}(a), the measured normal-state resistance change rate $\Delta R_{\text{N}}/R_{\text{N}}$ exhibits a monotonic decrease as the junction linewidth (and thus the total area) increases, which stands in stark contrast to the weakly area-dependent behavior characteristic of sub-micron counterparts.

More surprisingly, the annealing efficiency is also highly sensitive to the junction aspect ratio~\cite{aljthermal}. Utilizing the modified bridgeless Manhattan technique, the double-angle evaporation process creates two orthogonal sidewalls: the sidewall parallel to the top-electrode evaporation direction (direction 2, which defines the junction length $y$), and the sidewall parallel to the bottom-electrode evaporation direction (direction 1, which defines the junction width $x$), as shown in Fig.~\ref{fig:picture4}(b). For a rigorous controlled comparison, all JJs maintain consistent oxidation exposure ($100\ {\rm Torr}$ for $6\ {\rm h}$) and are subjected to an identical annealing temperature ($80^{\circ}{\rm C}$) and bias voltage ($V_{\rm anneal}=1.05\ {\rm V}$). Before applying the ABAA pulses, the normal-state resistance $R_{\text{N}}$ of these JJs is presented in Fig.~\ref{fig:picture4}(c). $R_{\text{N}}$ increases with the aspect ratio ($y/x$) and saturates when $y/x>1$ (note that the resistance-area product $R_{\text{N}}\times\text{S}$ monotonically increases with the aspect ratio; see Supplementary Material). Meanwhile, we observe that the normal-state resistance change rate $\Delta R_{\text{N}}/R_{\text{N}}$ after applying 200 pulses varies significantly with the aspect ratio ($y/x$) for a constant junction area ($xy \approx 2.3\ {\rm \mu m^{2}}$), as illustrated in Fig.~\ref{fig:picture4}(c). 

This effect primarily originates from the asymmetric structural properties of the orthogonal sidewalls. Specifically, the sidewall parallel to direction 2 contributes more prominently to resistance modulation while contributing less to the normal-state resistance $R_{\text{N}}$ compared to the one parallel to direction 1. This structural asymmetry is inherently linked to the double-angle shadow evaporation mechanics, as illustrated in Fig.~\ref{fig:picture4}(b): for the sidewall parallel to direction 2, the deposition flux is parallel to the plane of the bottom-electrode sidewall, forming a continuous, high-quality interface between the top and bottom Al layers. This pristine interface provides a high-resistance channel for electron transport (determining $R_{\text{N}}$) while serving as a low-impedance channel for ion migration during the ABAA process. Conversely, the shadow effect along the sidewall parallel to direction 1 results in a discontinuous, more disordered interface that suppresses the tuning response. Consequently, as $y$ increases, the expanding proportion of the high-quality sidewall interfaces facilitates more efficient ion transport, leading to the observed rise in $\Delta R_{\text{N}}/R_{\text{N}}$. However, applying this analysis to Fig.~\ref{fig:picture4}(a) shows that a smaller variation in the effective sidewall proportion drives a sharper change in $\Delta R_{\text{N}}/R_{\text{N}}$. Furthermore, the observation that the sidewall parallel to direction 2 exhibits higher resistance than that parallel to direction 1 deviates from intuitive expectations. These discrepancies indicate the presence of additional, as-yet-unclarified interface mechanisms. 

In conclusion, we demonstrate effective normal-state resistance tuning of micron-scale Josephson junctions via alternating-bias assisted annealing (ABAA). We observe gradual saturation of the ABAA tuning efficiency after pre-anneal thermal treatment. The tuning efficiency depends positively on the annealing temperature and bias voltage, while the breakdown probability at a given bias voltage is suppressed by elevated oxidation exposure due to barrier thickening and the consequent reduction in the internal electric field. Unlike their sub-micron counterparts, micron-scale JJs exhibit a pronounced area-dependent annealing efficiency. Moreover, we unveil the critical role of asymmetric sidewall effects on the tuning efficiency of micron-scale JJs. These process-related and geometric insights may contribute to optimizing the fabrication and tuning strategies of micron-scale JJs. Overall, this work provides a practical framework for the precise resistance control of micron-scale Josephson junctions, offering a critical pathway for the development of reliable, high-performance integrated superconducting quantum devices.

\section*{Supplementary Material}

See the supplementary material for additional details on (i) the dependence of tuning efficiency and critical current density ($J_{\text{c}}$) on oxidation exposure, (ii) the fabrication geometry, junction dimension measurements, and the aspect-ratio ($y/x$) dependence of the resistance-area product ($R_{\text{N}} \cdot S$), and (iii) the resistance tuning dynamics observed in outlying junction samples with abnormally high initial resistances.

\appendix

\begin{acknowledgments}
This work was partly supported by the Quantum Science and Technology-National Science and Technology Major Project (Grant Nos. 2021ZD0301702, 2024ZD0302000), the National Natural Science Foundation of China (NSFC) (Grant Nos. 12074179, 92476115, 12504579 and U21A20436), the Natural Science Foundation of Jiangsu Province (Grant Nos. BK20232002, BK20233001), Funded by Basic Research Program of Jiangsu (Grant No. BK20251248), the Natural Science Foundation of Shan-dong Province (Grant No. ZR2023LZH002).
\end{acknowledgments}

\section*{AUTHOR DECLARATIONS}
\section*{Conflict of Interest}
The authors have no conflicts to disclose.
\section*{Data Availability Statement}
The data that support the findings of this study are available from the corresponding author upon reasonable request.

\section*{REFERENCES}
\bibliographystyle{aipnum4-1}
\bibliography{ABAA}

@article{Krantz2019,
  title={A quantum engineer's guide to superconducting qubits},
  author={Krantz, Philip and Kjaergaard, Morten and Yan, Fei and Orlando, Terry P and Gustavsson, Simon and Oliver, William D},
  journal={Applied Physics Reviews},
  volume={6},
  number={2},
  pages={021318},
  year={2019},
  publisher={AIP Publishing},
  doi={https://doi.org/10.1063/1.5089550}
}

@article{Blais2021,
  title={Circuit quantum electrodynamics},
  author={Blais, Alexandre and Grimsmo, Arne L and Girvin, Steven M and Wallraff, Andreas},
  journal={Reviews of Modern Physics},
  volume={93},
  number={2},
  pages={025005},
  year={2021},
  publisher={APS},
  doi={https://doi.org/10.1103/RevModPhys.93.025005}
}

@article{Arute2019QuantumSupremacy,
  title={Quantum supremacy using a programmable superconducting processor},
  author={Arute, Frank and Arya, Kunal and Babbush, Ryan and Bacon, Dave and Bardin, Joseph C and Barends, Rami and Biswas, Rupak and Boixo, Sergio and Brandao, Fernando GSL and Buell, David A and others},
  journal={Nature},
  volume={574},
  number={7779},
  pages={505--510},
  year={2019},
  publisher={Nature Publishing Group UK London},
  doi={https://doi.org/10.1038/s41586-019-1666-5}
}

@article{Josephson1962,
  title={Possible new effects in superconductive tunnelling},
  author={Josephson, Brian David},
  journal={Physics Letters},
  volume={1},
  number={7},
  pages={251--253},
  year={1962},
  publisher={Elsevier},
  doi={https://doi.org/10.1016/0031-9163(62)91369-0}
}

@article{Ambegaokar1963,
  title={Tunneling between superconductors},
  author={Ambegaokar, Vinay and Baratoff, Alexis},
  journal={Physical Review Letters},
  volume={10},
  number={11},
  pages={486},
  year={1963},
  publisher={APS},
  doi={https://doi.org/10.1103/PhysRevLett.10.486}
}

@article{aljthermal,
  title={Aluminum Josephson junction microstructure and electrical properties modified by thermal annealing},
  author={Korshakov, Nikita D and Moskalev, Dmitry O and Soloveva, Anastasia A and Moskaleva, Daria A and Lotkov, Evgeniy S and Ibragimov, Artem R and Androschuk, Margarita V and Ryzhikov, Ilya A and Panfilov, Yuri V and Rodionov, Ilya A},
  journal={Scientific Reports},
  volume={14},
  number={1},
  pages={26066},
  year={2024},
  publisher={Nature Publishing Group UK London},
  doi={https://doi.org/10.1038/s41598-024-74071-7}
}

@article{Koch2007,
  title={Charge-insensitive qubit design derived from the Cooper pair box},
  author={Koch, Jens and Yu, Terri M and Gambetta, Jay and Houck, Andrew A and Schuster, David I and Majer, Johannes and Blais, Alexandre and Devoret, Michel H and Girvin, Steven M and Schoelkopf, Robert J},
  journal={Physical Review A},
  volume={76},
  number={4},
  pages={042319},
  year={2007},
  publisher={APS},
  doi={https://doi.org/10.1103/PhysRevA.76.042319}
}

@article{Blais2004a,
  title={Cavity quantum electrodynamics for superconducting electrical circuits: An architecture for quantum computation},
  author={Blais, Alexandre and Huang, Ren-Shou and Wallraff, Andreas and Girvin, Steven M and Schoelkopf, R Jun},
  journal={Physical Review A},
  volume={69},
  number={6},
  pages={062320},
  year={2004},
  publisher={APS},
  doi={https://doi.org/10.1103/PhysRevA.69.062320}
}

@article{MergedElementTransmon2020,
  title={Merged-element transmon},
  author={Zhao, Ruichen and Park, Sungoh and Zhao, Tongyu and Bal, Mustafa and McRae, Corey Rae H and Long, Junling and Pappas, DP},
  journal={Physical Review Applied},
  volume={14},
  number={6},
  pages={064006},
  year={2020},
  publisher={APS},
  doi={https://doi.org/10.1103/PhysRevApplied.14.064006}
}

@article{Mamin2021,
  title={Merged-element transmons: Design and qubit performance},
  author={Mamin, HJ and Huang, E and Carnevale, S and Rettner, Charles T and Arellano, Noel and Sherwood, MH and Kurter, Cihan and Trimm, B and Sandberg, Martin and Shelby, Robert M and others},
  journal={Physical Review Applied},
  volume={16},
  number={2},
  pages={024023},
  year={2021},
  publisher={APS},
  doi={https://doi.org/10.1103/PhysRevApplied.16.024023}
}

@article{SiliconMET2022,
  title={Towards merged-element transmons using silicon fins: The FinMET},
  author={Goswami, Aranya and McFadden, Anthony P and Zhao, Tongyu and Inbar, H and Dong, Jason T and Zhao, Ruichen and McRae, CRH and Simmonds, Raymond W and Palmstr{\o}m, Christopher J and Pappas, David P},
  journal={Applied Physics Letters},
  volume={121},
  number={6},
  pages={064001},
  year={2022},
  publisher={AIP Publishing},
  doi={https://doi.org/10.1063/5.0104950}
}

@article{sun2025broadband,
  title={Broadband merged-element Josephson parametric amplifier},
  author={Sun, Yuting and Li, Xianke and Wang, Qingyu and Bai, Tairong and Liao, Xudong and Lan, Dong and Zhao, Jie and Yu, Yang},
  journal={Applied Physics Letters},
  volume={126},
  number={24},
  pages={244005},
  year={2025},
  publisher={AIP Publishing},
  doi={https://doi.org/10.1063/5.0259358}
}

@article{Macklin2015JTWPA,
  title={A near--quantum-limited Josephson traveling-wave parametric amplifier},
  author={Macklin, Chris and O’brien, K and Hover, D and Schwartz, ME and Bolkhovsky, V and Zhang, X and Oliver, WD and Siddiqi, I},
  journal={Science},
  volume={350},
  number={6258},
  pages={307--310},
  year={2015},
  publisher={American Association for the Advancement of Science},
  doi={https://doi.org/10.1126/science.aaa8525}
}

@article{Planat2020PhotonicCrystalJTWPA,
  title={Photonic-crystal Josephson traveling-wave parametric amplifier},
  author={Planat, Luca and Ranadive, Arpit and Dassonneville, R{\'e}my and Puertas Mart{\'\i}nez, Javier and L{\'e}ger, S{\'e}bastien and Naud, C{\'e}cile and Buisson, Olivier and Hasch-Guichard, Wiebke and Basko, Denis M and Roch, Nicolas},
  journal={Physical Review X},
  volume={10},
  number={2},
  pages={021021},
  year={2020},
  publisher={APS},
  doi={https://doi.org/10.1103/PhysRevX.10.021021}
}

@article{Chang2025JTWPA,
  title={Josephson traveling-wave parametric amplifier based on a low-intrinsic-loss lumped-element coplanar waveguide},
  author={Chang, CW Sandbo and Van Loo, Arjan F and Hung, Chih-Chiao and Zhou, Yu and Gnandt, Christian and Tamate, Shuhei and Nakamura, Yasunobu},
  journal={Physical Review Applied},
  volume={24},
  number={4},
  pages={044081},
  year={2025},
  publisher={APS},
  doi={https://doi.org/10.1103/qhl6-cz2z}
}

@article{Boselli2025JTWPAEchoMitigation,
  title={Observation and mitigation of microwave echoes from dielectric defects in Josephson traveling-wave amplifiers},
  author={Boselli, Matteo and Grebel, Joel and Peugeot, Ambroise and Dassonneville, R{\'e}my and Huard, Benjamin and Bienfait, Audrey},
  journal={Physical Review Applied},
  volume={24},
  number={3},
  pages={034040},
  year={2025},
  publisher={APS},
  doi={https://doi.org/10.1103/4h9r-5hv8}
}

@article{laserscaleup,
  title={Laser-annealing Josephson junctions for yielding scaled-up superconducting quantum processors},
  author={Hertzberg, Jared B and Zhang, Eric J and Rosenblatt, Sami and Magesan, Easwar and Smolin, John A and Yau, Jeng-Bang and Adiga, Vivekananda P and Sandberg, Martin and Brink, Markus and Chow, Jerry M and others},
  journal={npj Quantum Information},
  volume={7},
  number={1},
  pages={129},
  year={2021},
  publisher={Nature Publishing Group UK London},
  doi={https://doi.org/10.1038/s41534-021-00464-5}
}

@article{Granata2007LaserTrim,
  title={Localized laser trimming of critical current in niobium based Josephson devices},
  author={Granata, C and Vettoliere, A and Petti, L and Rippa, M and Ruggiero, B and Mormile, P and Russo, M},
  journal={Applied physics letters},
  volume={90},
  number={23},
  pages={232503},
  year={2007},
  publisher={AIP Publishing},
  doi={https://doi.org/10.1063/1.2746060}
}

@article{laserhighperf,
  title={High-performance superconducting quantum processors via laser annealing of transmon qubits},
  author={Zhang, Eric J and Srinivasan, Srikanth and Sundaresan, Neereja and Bogorin, Daniela F and Martin, Yves and Hertzberg, Jared B and Timmerwilke, John and Pritchett, Emily J and Yau, Jeng-Bang and Wang, Cindy and others},
  journal={Science Advances},
  volume={8},
  number={19},
  pages={eabi6690},
  year={2022},
  publisher={American Association for the Advancement of Science},
  doi={https://doi.org/10.1126/sciadv.abi6690}
}

@article{laserfixedfreq,
  title={Effects of laser-annealing on fixed-frequency superconducting qubits},
  author={Kim, Hyunseong and Jünger, Christian and Morvan, Alexis and Barnard, Edward S and Livingston, William P and Altoé, M and Kim, Yosep and Song, Chengyu and Chen, Larry and Kreikebaum, John Mark and others},
  journal={Applied Physics Letters},
  volume={121},
  number={14},
  pages={142601},
  year={2022},
  publisher={AIP Publishing},
  doi={https://doi.org/10.1063/5.0102092}
}

@article{ebeamanneal,
  title={Electron-beam annealing of Josephson junctions for frequency tuning of quantum processors},
  author={Balaji, Yashwanth and Acharya, Narendra and Armstrong, Robert and Crawford, Kevin G and Danilin, Sergey and Dixon, Thomas and Kennedy, Oscar W and Pothuraju, Renuka Devi and Shahbazi, Kowsar and Shelly, Connor D},
  journal={arXiv preprint arXiv:2402.17395},
  year={2024},
  url={https://arxiv.org/abs/2402.17395}
}

@article{red1fnoise,
  title={Reduction of low-frequency 1/f noise in Al--AlOx--Al tunnel junctions by thermal annealing},
  author={Julin, JK and Koppinen, PJ and Maasilta, IJ},
  journal={Applied Physics Letters},
  volume={97},
  number={15},
  pages={152501},
  year={2010},
  publisher={AIP Publishing},
  doi={https://doi.org/10.1063/1.3500823}
}

@article{Pavolotsky2011NbAlAnnealing,
  title={Aging-and annealing-induced variations in Nb/Al--AlOx/Nb tunnel junction properties},
  author={Pavolotsky, Alexey B and Dochev, Dimitar and Belitsky, Victor},
  journal={Journal of Applied Physics},
  volume={109},
  number={2},
  pages={024502},
  year={2011},
  publisher={AIP Publishing},
  doi={https://doi.org/10.1063/1.3532040}
}

@article{Lehnert1992NbThermalAnneal,
  title={Thermal annealing properties of Nb-Al/AlOx-Nb tunnel junctions},
  author={Lehnert, T and Billon, D and Grassl, C and Gundlach, KH},
  journal={Journal of Applied Physics},
  volume={72},
  number={7},
  pages={3165--3168},
  year={1992},
  publisher={American Institute of Physics},
  doi={https://doi.org/10.1063/1.351479}
}

@article{Koppinen2007TunnelStabilization,
  title={Complete stabilization and improvement of the characteristics of tunnel junctions by thermal annealing},
  author={Koppinen, PJ and V{\"a}ist{\"o}, LM and Maasilta, IJ},
  journal={Applied Physics Letters},
  volume={90},
  number={5},
  pages={053503},
  year={2007},
  publisher={AIP Publishing},
  doi={https://doi.org/10.1063/1.2437662}
}

@article{abaaoxide,
  title={Alternating-bias assisted annealing of amorphous oxide tunnel junctions},
  author={Pappas, David P and Field, Mark and Kopas, Cameron J and Howard, Joel A and Wang, Xiqiao and Lachman, Ella and Oh, Jinsu and Zhou, Lin and Gold, Alysson and Stiehl, Gregory M and others},
  journal={Communications Materials},
  volume={5},
  number={1},
  pages={150},
  year={2024},
  publisher={Nature Publishing Group UK London},
  doi={https://doi.org/10.1038/s43246-024-00596-z}
}

@article{abaaprecision,

  title={Precision frequency tuning of tunable transmon qubits using alternating-bias assisted annealing},
  author={Wang, Xiqiao and Howard, Joel and Sete, Eyob A and Stiehl, Greg and Kopas, Cameron and Poletto, Stefano and Wu, Xian and Field, Mark and Sharac, Nicholas and Eckberg, Christopher and others},
  journal={2024 IEEE International Conference on Quantum Computing and Engineering (QCE)},
  volume={1},
  pages={1315--1323},
  year={2024},
  organization={IEEE},
  url={https://ieeexplore.ieee.org/abstract/document/10821467}
}

@article{Kennedy2025,
  title={Josephson Junction Tuning Described by Depinning Physics},
  author={Kennedy, Oscar W and Cole, Jared H and Shelly, Connor D},
  journal={Physical Review Letters},
  volume={135},
  number={19},
  pages={196202},
  year={2025},
  publisher={APS},
  doi={https://doi.org/10.1103/xkqs-grnd}
}

@article{Cabrera1949,
  title={Theory of the oxidation of metals},
  author={Cabrera, N and Mott, Nevill Francis},
  journal={Reports on Progress in Physics},
  volume={12},
  number={1},
  pages={163},
  year={1949},
  doi={https://doi.org/10.1088/0034-4885/12/1/308}
}

@article{Cai2012,
  title={Temperature and pressure dependent Mott potentials and their influence on self-limiting oxide film growth},
  author={Cai, Na and Zhou, Guangwen and M{\"u}ller, Kathrin and Starr, David E},
  journal={Applied Physics Letters},
  volume={101},
  number={17},
  pages={171605},
  year={2012},
  publisher={AIP Publishing},
  doi={https://doi.org/10.1063/1.4764552}
}

@article{Kreikebaum2020WaferScaleJJ,
  title={Improving wafer-scale Josephson junction resistance variation in superconducting quantum coherent circuits},
  author={Kreikebaum, JM and O'Brien, KP and Morvan, A and Siddiqi, I},
  journal={Superconductor Science and Technology},
  volume={33},
  number={6},
  pages={06LT02},
  year={2020},
  publisher={IOP Publishing},
  doi={https://doi.org/10.1088/1361-6668/ab8617}
}

@article{Costache2012MultiangleShadowEvap,
  title={Lateral metallic devices made by a multiangle shadow evaporation technique},
  author={Costache, Marius V and Bridoux, German and Neumann, Ingmar and Valenzuela, Sergio O},
  journal={Journal of Vacuum Science \& Technology B},
  volume={30},
  number={4},
  pages={04E105},
  year={2012},
  publisher={AIP Publishing},
  doi={https://doi.org/10.1116/1.4722982}
}

@article{Zhang2017BridgeFreeJJ,
  title={Bridge-free fabrication process for Al/AlOx/Al Josephson junctions},
  author={Zhang, Ke and Li, Meng-Meng and Liu, Qiang and Yu, Hai-Feng and Yu, Yang},
  journal={Chinese Physics B},
  volume={26},
  number={7},
  pages={078501},
  year={2017},
  publisher={Chinese Physical Society and IOP Publishing Ltd},
  doi={https://doi.org/10.1088/1674-1056/26/7/078501}
}

@article{Dunsworth2017CapacitiveLoss,
  title={Characterization and reduction of capacitive loss induced by sub-micron Josephson junction fabrication in superconducting qubits},
  author={Dunsworth, A and Megrant, A and Quintana, C and Chen, Zijun and Barends, R and Burkett, B and Foxen, B and Chen, Yu and Chiaro, B and Fowler, A and others},
  journal={Applied Physics Letters},
  volume={111},
  number={2},
  pages={022601},
  year={2017},
  publisher={AIP Publishing},
  doi={https://doi.org/10.1063/1.4993577}
}

@article{pop2012fabrication,
  title={Fabrication of stable and reproducible submicron tunnel junctions},
  author={Pop, Ioan Mihai and Fournier, T and Crozes, T and Lecocq, Florent and Matei, Iulian and Pannetier, Bernard and Buisson, Olivier and Guichard, Wiebke},
  journal={Journal of Vacuum Science \& Technology B},
  volume={30},
  number={1},
  pages={010607},
  year={2012},
  publisher={AIP Publishing},
  doi={https://doi.org/10.1116/1.3673790}
}

@article{osman2021simplified,
  title={Simplified Josephson-junction fabrication process for reproducibly high-performance superconducting qubits},
  author={Osman, A and Simon, J and Bengtsson, A and Kosen, S and Krantz, P and P Lozano, D and Scigliuzzo, M and Delsing, P and Bylander, Jonas and Fadavi Roudsari, A},
  journal={Applied Physics Letters},
  volume={118},
  number={6},
  pages={064002},
  year={2021},
  publisher={AIP Publishing},
  doi={https://doi.org/10.1063/5.0037093}
}

@article{pishchimova2023improving,
  title={Improving Josephson junction reproducibility for superconducting quantum circuits: Junction area fluctuation},
  author={Pishchimova, Anastasiya A and Smirnov, Nikita S and Ezenkova, Daria A and Krivko, Elizaveta A and Zikiy, Evgeniy V and Moskalev, Dmitry O and Ivanov, Anton I and Korshakov, Nikita D and Rodionov, Ilya A},
  journal={Scientific reports},
  volume={13},
  number={1},
  pages={6772},
  year={2023},
  publisher={Nature Publishing Group UK London},
  doi={https://doi.org/10.1038/s41598-023-34051-9}
}

@article{takahashi2023uniformity,
  title={Uniformity improvement of Josephson-junction resistance by considering sidewall deposition during shadow evaporation for large-scale integration of qubits},
  author={Takahashi, Tsuyoshi and Kouma, Norinao and Doi, Yoshiyasu and Sato, Shintaro and Tamate, Shuhei and Nakamura, Yasunobu},
  journal={Japanese Journal of Applied Physics},
  volume={62},
  number={SC},
  pages={SC1002},
  year={2023},
  publisher={IOP Publishing},
  doi={https://doi.org/10.35848/1347-4065/aca256}
}

@article{moskaleva2025wafer,
  title={Wafer-scale uniformity improvement of Dolan-bridge Josephson junction by shadow evaporation bias correction},
  author={Moskaleva, Daria A and Korshakov, Nikita D and Moskalev, Dmitry O and Soloveva, Anastasiya A and Matanin, Alexey R and Malevannaya, Elizaveta I and Smirnov, Nikita S and Teleganov, Maksim I and Panfilov, Yuri V and Rodionov, Ilya A},
  journal={Scientific Reports},
  volume={15},
  number={1},
  pages={28097},
  year={2025},
  publisher={Nature Publishing Group UK London},
  doi={https://doi.org/10.1038/s41598-025-08787-5}
}

@article{kempf2013characterization,
  title={Characterization of the reliability and uniformity of an anodization-free fabrication process for high-quality Nb/Al--AlO x/Nb Josephson junctions},
  author={Kempf, Sebastian and Ferring, A and Fleischmann, Andreas and Gastaldo, Loredana and Enss, Christian},
  journal={Superconductor Science and Technology},
  volume={26},
  number={6},
  pages={065012},
  year={2013},
  publisher={IOP Publishing},
  doi={https://doi.org/10.1088/0953-2048/26/6/065012}
}

@article{budoyo2026characterization,
  title={Characterization of Josephson Junction Aging and Annealing Under Different Environments},
  author={Budoyo, Rangga P and Kajen, Rasanayagam S and Cheah, Bing Wen and Nguyen, Long H and Dumke, Rainer},
  journal={arXiv preprint arXiv:2602.23888},
  year={2026},
  url={https://arxiv.org/abs/2602.23888}
}

@article{song2026improving,
  title={Improving coherence and stability of superconducting qubits by thermal annealing in vacuum},
  author={Song, Juan and Yan, Haisheng and Song, Yu and Liang, Xuehui and Sun, Weijie and Chen, Mo and Mi, Zhenyu and Xue, Guangming and Chen, Cheng and Ma, Yanjun and Yu, Haifeng},
  journal={Applied Physics Letters},
  volume={128},
  number={4},
  pages={044001},
  year={2026},
  publisher={AIP Publishing},
  doi={https://doi.org/10.1063/5.0299372}
}

@ARTICLE{384565,
  author={Kleinsasser, A.W. and Miller, R.E. and Mallison, W.H.},
  journal={IEEE Transactions on Applied Superconductivity}, 
  title={Dependence of critical current density on oxygen exposure in Nb-AlO/sub x/-Nb tunnel junctions}, 
  year={1995},
  volume={5},
  number={1},
  pages={26-30},
  doi={https://doi.org/10.1109/77.384565}}

@article{chen_distinguishing_2024,
	title = {Distinguishing the impact of oxidation on the {Josephson} junction oxide barrier through the 1/f behavior},
	volume = {125},
	issn = {0003-6951},
	doi = {10.1063/5.0223366},
	number = {9},
	journal = {Applied Physics Letters},
	author = {Chen, Yong and Duan, Peng and Jia, Zhi-Long and Yang, Xin-Xin and Du, Lei and Tao, Hao-Ran and Zhang, Chi and Guo, Liang-Liang and Zhang, Hai-Feng and Wang, Tian-Le and Zhao, Ze-An and Yang, Xiao-Yan and Zhang, Sheng and Zhao, Ren-Ze and Wang, Peng and Kong, Wei-Cheng and Guo, Guo-Ping},
	month = aug,
	year = {2024},
	pages = {094001},
}

@ARTICLE{6967749,
  author={Tolpygo, Sergey K. and Bolkhovsky, Vladimir and Weir, Terence J. and Johnson, Leonard M. and Gouker, Mark A. and Oliver, William D.},
  journal={IEEE Transactions on Applied Superconductivity}, 
  title={Fabrication Process and Properties of Fully-Planarized Deep-Submicron Nb/Al–  $\hbox{AlO}_{\rm x}\hbox{/Nb} $ Josephson Junctions for VLSI Circuits}, 
  year={2015},
  volume={25},
  number={3},
  pages={1-12},
  doi={10.1109/TASC.2014.2374836},
  }

@ARTICLE{7851016,
  author={Tolpygo, Sergey K. and Bolkhovsky, Vladimir and Zarr, Scott and Weir, T. J. and Wynn, Alex and Day, Alexandra L. and Johnson, L. M. and Gouker, M. A.},
  journal={IEEE Transactions on Applied Superconductivity}, 
  title={Properties of Unshunted and Resistively Shunted Nb/AlOx-Al/Nb Josephson Junctions With Critical Current Densities From 0.1 to 1 mA/μm2}, 
  year={2017},
  volume={27},
  number={4},
  pages={1-15},
  doi={10.1109/TASC.2017.2667403},
  }

\end{document}